\documentclass[preprintnumbers, floatfix, preprintnumbers, superscriptaddress,nofootinbib]{revtex4}
\usepackage{graphicx}
\usepackage{appendix}
\usepackage{microtype}
\usepackage{amsmath}
\usepackage{amssymb}
\usepackage{subfigure}
\usepackage{hyperref}
\usepackage{url}
\usepackage{xcolor}
\usepackage{color}
\usepackage{mathrsfs}
\usepackage{calrsfs}
\usepackage{amsfonts}
\usepackage{lipsum}
\usepackage{eufrak}
\usepackage{tabularx}
\usepackage{eucal}
\usepackage{latexsym}
\usepackage{ragged2e}
\usepackage{epsfig}
\usepackage{textcomp}

\usepackage{caption}
\DeclareCaptionJustification{justified}{\leftskip=0pt \rightskip=0pt \parfillskip=0pt plus 1fil}
\definecolor{vividviolet}{rgb}{0.62, 0.0, 1.0}
\definecolor{amaranth}{rgb}{0.9, 0.17, 0.31}
\definecolor{palatinateblue}{rgb}{0.15, 0.23, 0.89}
\definecolor{brightpink}{rgb}{1.0, 0.0, 0.5}
\definecolor{cornflowerblue}{rgb}{0.39, 0.58, 0.93}
\definecolor{deepcarminepink}{rgb}{0.94, 0.19, 0.22}
\definecolor{radicalred}{rgb}{1.0, 0.21, 0.37}

\hypersetup{ linktoc=all,
	colorlinks, linkcolor={palatinateblue},
	citecolor={brightpink}, urlcolor={amaranth}
}

\graphicspath{{Images/}}

\renewcommand{\d}[1]{\ensuremath{\operatorname{d}\!{#1}}}

\def\sideremark#1{\ifvmode\leavevmode\fi\vadjust{\vbox to0pt{\vss
			\hbox to 0pt{\hskip\hsize\hskip1em
				\vbox{\hsize1.3cm\tiny\raggedright\pretolerance10000
					\noindent #1\hfill}\hss}\vbox to8pt{\vfil}\vss}}}%
\def\beq{\begin{equation}}
	\def\eeq{\end{equation}}

\begin{document}

\title{Einstein pressure from first law of thermodynamics without specifying horizons}

\author{Daniele \surname{Gregoris}}
\email{danielegregoris@libero.it}
\affiliation{Centre For Cosmology and Science Popularization (CCSP), SGT University, Gurugram, Delhi-NCR, Haryana 122505, India}
\affiliation{ICRANet Piazzale della Repubblica, 10 -65122, Pescara, Italy}

\author{She-Sheng \surname{Xue}}
\email{shesheng.xue@icranet.org;  she-sheng.xue@cern.ch}
\affiliation{ICRANet Piazzale della Repubblica, 10 -65122, Pescara, Italy}
\affiliation{Physics Department, Sapienza University of Rome, Rome, Italy}
\affiliation{INFN, Sezione di Perugia, Perugia, Italy}
\affiliation{ICTP-AP, University of Chinese Academy of Sciences, Beijing, China}

\begin{abstract}
In the context of relativistic gravitational theories, it is popularly believed that the definition of thermodynamical quantities requires the existence of an \lq\lq horizon",  which is a boundary in spacetime satisfying prescribed conditions. Without specifying any horizon, we will show in this paper that the pressure entering the Einstein equations can be derived from the first law of thermodynamics by identifying the internal energy with the Hawking mass. We will explicitly demonstrate our claim in the four explicit cases of a homogeneous and isotropic universe, of static and spherically symmetric black holes, and of the Lema\^itre-Tolman-Bondi and McVittie (or Einstein-Strauss) spacetimes. The last case will allow us to study the relationship between the Clausius law and Bondi mass loss(gain) formula. Our procedure does not rely on either the notion of horizons or the existence of Killing Vector Fields. Our procedure and result fully comply with the general covariance of General Relativity and with the Copernican principle in homogeneous and isotropic cosmology. 
\end{abstract}

\maketitle

\section{Introduction}

The interplay between thermodynamics and general relativity has garnered considerable attention in the literature. The laws governing the evolution of black holes can be re-cast in a form analogous to the laws of thermodynamics \cite{bek1,hawt}, the information concealed by a black hole horizon is quantified by a notion of entropy \cite{information}, and the (ir)reversibility of processes of energy extraction has been scrutinized in \cite{ruffini}. Hawking-Bekenstein area law has been reconciled with Penrose's Weyl curvature conjecture in \cite{gregorisong}. Furthermore, the boosted energy flow across a black hole horizon resembles Clausius' law \cite{waldqft}, and the Einstein equations can be obtained from notions of entropy and energy flux \cite{prlj}.

All these studies relating thermodynamics and general relativity assume that the spacetime exhibits an \lq\lq horizon". In fact, they explicitly exploit the properties of such a hypersurface in several different ways, for example, using the fact that it is a null hypersurface and/or that it constitutes a one-way membrane. Nevertheless, nothing from that literature seems to forbid the construction of a meaningful thermodynamical paradigm off-horizon.  In fact, the principle of general covariance stipulates the equivalent goodness of any system of coordinates \cite{grossmann} (for modern treatment see \cite[Sect.17.7]{MTW} and \cite{reality}): if a certain physical law holds in a frame exhibiting an horizon, it shall hold in any other frame as well otherwise it would be nothing else than a coordinate artifact.  In the context of a homogeneous and isotropic universe, any spatial point must be indistinguishable from any other when performing a measurement: this is the so-called Copernican principle \cite{drake}. It should also be emphasized that 't Hooft explicitly wrote {\it given any closed surface, we can represent all that happens inside it by degrees of freedom on this surface itself} \cite{holo1}. Thus, a  construction of a thermodynamical paradigm requiring the existence of some \lq\lq horizon" is not satisfactory.

In this paper, restricting our attention to the computation of the pressure, we will reconcile the formulation of the first law of thermodynamics for gravitational spacetimes with the principle of general covariance. In fact, we will show that the pressure, computed as the variation of the internal energy with respect to the volume of the system at fixed entropy and number of particles, matches the $rr$ component of the Einstein tensor computed directly from the assigned spacetime metric. We dub the former as \lq\lq thermal pressure" and the latter as \lq\lq Einstein pressure".  We identify the internal energy of the system, contained inside some arbitrary surface ${\mathcal S}$ not necessarily bounded by a horizon, with the Hawking mass \cite{haw1968}.  We do not assume any explicit modelling for the entropy because it is not the conjugate variable of the pressure \cite{landau}. We will support this claim through explicit computations for several spacetimes, which exhibit different types of geometrical symmetries of interest in the realm of relativistic gravitational theories, which constitute specific exemplifications of our generic framework {\it On thermodynamic systems of quasi-local Hawking mass and Willmore energy} \cite{zenodo}.

Our paper is organized as follows. In Sect.\ref{ss2} we will introduce and motivate the assumptions of our procedure, while we will provide the explicit calculations and results in Sect.\ref{ss3}. The latter is divided into four parts corresponding to the cases of a homogeneous and isotropic universe, of static spherically symmetric black holes, and of the Lema\^itre-Tolman-Bondi and McVittie (or Einstein-Strauss) spacetimes. We will conclude in Sect.\ref{ss4} by recapitulating our results and the assumptions from which they follow, providing their interpretation and outlining a possible route for developing a complete thermodynamical paradigm without the need of any notion of \lq\lq horizon". In this paper, we adopt geometrized units; an overdot denotes a derivative with respect to time, and a prime with respect to the radial coordinate.

\section{Pressure from First law of thermodynamics with Hawking mass  }
\label{ss2}

We will assume the first law of thermodynamics $\d U=\delta Q -P \d V$. 
Let us first scrutinize the $\delta Q$ term. We will assume the validity of the mixed-rank temporal-spatial ($0i$) component of the Einstein equations, namely $G^{0}{}_{i}=8\pi T^{0}{}_{i}$. We will quantify the matter-energy flow across a generic spacelike surface of element $ \d \Sigma^i$ adopting Wald's formalism \cite{waldqft} (see also \cite[Eq.(17)]{ref2}):
\beq
\label{flow}
\delta Q \propto \int T^{0}{}_{i} \d \Sigma^i\,.
\eeq
In Eq.(\ref{flow}), $\delta Q$ does not necessarily represent a flow of heat, but it should be interpreted as a flow of energy and of particles. Moving to outgoing/ingoing null coordinates, Wald's matter-energy flow relates to Bondi mass loss(gain) formula because $T^{t}{}_{r}=0 \Leftrightarrow T^{u}{}_{u}=0$ \cite{bondi}.
Therefore, the joint constraints of fixed entropy and number of particles imply $G^{0}{}_{i}=0$. This is consistent also with the splitting of the stress-energy tensor with respect to the observer's worldline \cite[Eq.(14)]{vanelst}. We note that we are not assuming the process to be reversible, and we have not invoked the Clausius law. By implementing the $(0i)$ component energy flow $\delta Q$ (\ref{flow}) in  Clausius law $\delta Q=T \d S$, using the Unruh temperature, the entropy area law and the contracted Bianchi identities, Jacobson obtained the full system of (Einstein) gravitational field equations on Rindler horizons \cite{prlj}. In this  paper, we do not scrutinize the energy flow $T^{0}{}_{i}=0$ of the matter sector, nor the Einstein equation  $G^{0}{}_{i}=8\pi T^{0}{}_{i}$; we only {\it define} the thermodynamic pressure (\ref{thermorel}) off horizon, demanding the constancy of   entropy --without the need of entering into the details of modeling entropy and temperature-- and show that such thermodynamic pressure is identical to the Einstein pressure $\frac{G^{r}{}_{r}}{8\pi}$.

Thus, our $\delta Q$ should account for the joint term $T \d S +\mu \d N$ in the first law of thermodynamics, yielding \cite{landau} 
\beq 
\label{thermorel}
T=\frac{\partial U}{\partial S}\bigg |_{V,N} \,, \qquad P=-\frac{\partial U}{\partial V}\bigg |_{S,N} \,, \qquad \mu=\frac{\partial U}{\partial N}\bigg |_{V,S}\, ,
\eeq
where $U$, $P$, $V$, $T$, $S$, $\mu$, and $N$ denote the internal energy, pressure, volume, temperature, entropy, chemical potential and number of particles. For computing the pressure in this paper, we will need to introduce notions for the internal energy and volume {\it only}, and do not need notions for entropy and number of particles: the latter, in fact, are not the relevant conjugate variables. Pressure is the intensive variable thermodynamically conjugate to volume, appearing as its Legendre-dual partner in the fundamental relation and in the work term $-P \d V$. In contrast, entropy is conjugate to temperature and enters the heat term, and the chemical potential relates to the energetic response in the variation of the number of particles. We note that the computation of the pressure shall be carried out at fixed $S$ and fixed $N$ simultaneously\footnote{We note that our formulation of $\delta Q$ is unable to distinguish between change of entropy due to heat flows and change of entropy due to particle production phenomena.}: this corresponds to require $\delta Q=0$.

We will restrict our analysis to spacetimes with (at least)  spherical symmetry, which fall inside the class
\cite[Eq.(16.20)]{exact}
\beq
\label{ssymmetry}
\operatorname{d} s^2 =  -e^{2p}\operatorname{d} t^2 + e^{2q}\operatorname{d} r^2 + Y ^2(\operatorname{d} \theta^2 + \sin^2 \theta \operatorname{d} \phi^2)\,, \qquad  p \equiv p(t,r)\,, \qquad q \equiv q(t,r)\,, \qquad Y \equiv Y(t,r)\,.
\eeq
Therefore, the volume change is given by $\d V=A({\mathcal S}) \d{Y}_\perp =4\pi Y^2 \delta Y$, where  $\d Y_\perp \equiv \delta Y$ is the infinitesimal change in the radial direction. In configurations with spherical symmetry, the areal radius bears a geometrical meaning in terms of the surface area $Y=\sqrt{A({\mathcal S})/(4 \pi)}$ of a sphere centered in $Y=0$ \cite[Eq.(6.1.3)]{wald}, and it reduces to the coordinate $r$ in static spacetimes.  Although proper and coordinate volumes differ, the quantity $A=4\pi  Y^2$ can be regarded as the transverse proper area, implying that $P \cdot A({\mathcal S})$ can be correctly interpreted as a force, and finally, multiplying by the radial displacement, $-P \d V$ as a mechanical work, as needed for a well-posed first law \cite{pad1}.    This is equivalent to considering the so-called  {\it areal volume} $V=\frac{4 \pi}{3} Y^3$ with no assumptions made on whether these spatial regions are bounded by a horizon.  

Next, we  identify the internal energy contained in a region bounded by the surface ${\mathcal S}$ with the  quasi-local Hawking mass \cite{haw1968}
\beq
\label{hawmass}
U \equiv M({\mathcal S}) = \frac{\sqrt{A({\mathcal S})}}{(4 \pi)^{\frac{3}{2}}}  \left(2\pi -\oint_{\mathcal S} \mu \rho  \right) \,,
\eeq
where $\rho$ and $\mu$ are the rates of convergence of a bundle of ingoing/outgoing light rays \cite{NPC}. We recall that Hawking mass is not affected by ambiguities in the choice of the null frame \cite{memory}.

Combining all these considerations together, we will compute the pressure entering the first law of thermodynamics as
\beq
\label{Pgenfin}
P=-\frac{\d M({\mathcal S})}{4 \pi Y^2 \operatorname{d} Y}\bigg |_{S,N}\,.
\eeq
In this paper, we study the thermodynamical pressure  $P$  of General Relativity systems described by the Hawking mass $M({\mathcal S})$ as their positive internal energy. However, our result 
\beq
P=-\frac{\d M({\mathcal S})}{4 \pi Y^2 \operatorname{d} Y}\bigg |_{S,N}=
\frac{G^{r}{}_{r}}{8\pi}
\eeq
holds not only for $M({\mathcal S})>0$, but also for $M({\mathcal S})<0$, such as in anti-de Sitter spacetime \cite{hawkingpositive}. The latter case requires more investigation, provided other thermodynamical functions  and states are further studied.

\section{Computation of the pressure in some Explicit cases}
\label{ss3}

In this section, we will demonstrate that the pressure obtained from the first law of thermodynamics matches the pressure from the Einstein tensor. The crucial aspect of our proposal is that the notion of \lq\lq horizon" shall not play any role in this derivation. We will discuss the explicit cases of a homogeneous and isotropic Friedmann-Lema\^itre-Robertson-Walker universe, of static and spherically symmetric black holes, of the Lema\^itre-Tolman-Bondi and of the McVittie (or Einstein-Strauss) spacetimes.  We will show that the constraints of fixed entropy and number of particles are non-trivial only in the latter case of the McVittie (or Einstein-Strauss) spacetime.

\subsection{Homogeneous and isotropic universe}
\label{sectfrw}

We describe the homogeneous and isotropic universe by adopting the Friedmann-Lema\^itre-Robertson-Walker metric
\beq
\label{frwsp}
\operatorname{d}s^2=-\operatorname{d}t^2 +a^2 [\operatorname{d}r^2 +\Sigma^2\operatorname{d}\Omega^2]\,,
\eeq
where $a \equiv a(t)$ and $\Sigma \equiv \Sigma(r)=[\sin r, \, r,\, \sinh r]$ for a closed, flat and hyperbolic universe, respectively. The spatial curvature is
$
k=-\frac{(\Sigma') ^2 -1}{\Sigma^2}=-\frac{\Sigma ''}{\Sigma}=[1,\,0,\,-1]
$.
By using the definition of Einstein tensor 
\beq
\label{defG}
G_{\mu\nu}:=R_{\mu\nu}-\frac{1}{2}g_{\mu\nu}R\,,
\eeq
a direct computation delivers
\beq
G^{r}{}_{r}=-2\left[\dot H  +\frac{3 H^2}{2} + \frac{k} {2 a^2}
\right] \,,
\eeq
where $H\equiv H(t)=\frac{\dot a}{a}$ is the Hubble function.

On the other hand, denoting $Y\equiv Y(t,r):=a\cdot \Sigma$ the areal radius, the Hawking mass reads as
\beq
\label{hawfrw}
\rho,\,\mu=\frac{\Sigma' \mp \dot a \Sigma}{\sqrt{2}Y}  \qquad \Rightarrow \qquad M({\mathcal S})=\frac{Y^3}{2}\left(H^2 +\frac{k}{a^2}\right) \,.
\eeq
We obtain  the radial derivative of the Hawking mass 
\beq
\label{massvar}
\frac{\d M({\mathcal S})}{\operatorname{d} Y}= \left[\dot H Y^2 +\frac{3 H^2 Y^2}{2} +k \frac{Y^2}{2 a^2} \right]=\left(\dot H +\frac{3 H^2}{2} + \frac{ k}{2 a^2} \right)Y^2\,,
\eeq
by using 
\begin{eqnarray}
\label{Mvar}
\frac{\operatorname{d} }{\operatorname{d} Y} \left(\frac{Y^3 H^2}{2}\right)  =
H \frac{\operatorname{d} H}{\operatorname{d} t}\frac{\operatorname{d} t}{\operatorname{d} Y} Y^3+\frac{3 H^2 Y^2}{2}    = H \frac{\dot H}{ \dot a \Sigma}Y^3+\frac{3 H^2 Y^2}{2}=\left( \dot H+\frac{3 H^2 }{2}\right) Y^2 \,,
\end{eqnarray}
and 
\begin{eqnarray}
\frac{\operatorname{d}}{\operatorname{d} Y} \left(\frac{Y^3 k}{2 a^2}\right)   &=&  \frac{\operatorname{d} }{2 \operatorname{d} Y}  \left( \frac{1-(\Sigma')^2}{\Sigma^2 a^2}a^3\Sigma^3 \right) =\frac{\operatorname{d} }{2 \operatorname{d} Y}\left( [1-(\Sigma')^2] Y   \right) \\
&=&\frac{1}{2}\left[ [1-(\Sigma')^2] -2 Y  \Sigma'\Sigma'' \cdot \frac{\operatorname{d} r}{\operatorname{d} Y}  \right] \nonumber\\
&=& \frac{1}{2}\left[ -k\Sigma^2-2\Sigma \Sigma'' \right] 
= \frac{1}{2}[-k \Sigma^2 +2k\Sigma^2] =\frac{k \Sigma^2 }{2}  \\
&=&\frac{k Y^2}{2 a^2}  \,.
\end{eqnarray}
Eventually, the thermal pressure (\ref{thermorel}) turns out to be
\beq
\label{ident}
P=-\frac{\operatorname{d} M ({\mathcal S})}{A( {\mathcal S})\, \operatorname{d} Y}\bigg |_{S,N}=-\frac{1}{4 \pi}\left[\dot H  +\frac{3 H^2}{2} + \frac{k} {2 a^2}
\right] =\frac{G^{r}{}_{r}}{8 \pi}\,.
\eeq
We note that no use of the Clausius law $\delta Q=T\operatorname{d}S$ has been made because: {\it (i)} pressure is not the conjugate variable of entropy (essentially it is because $S$ is treated as a constant in its computation); {\it (ii)} the Friedmann-Lema\^itre-Robertson-Walker geometry is isotropic and homogenous in adiabatic evolution, and consequently a notion of heat flow from a certain spatial point to another would be inconsistent.

Thus, our procedure does not derive the Friedmann equation on an \lq\lq horizon" and then extend it at some arbitrary location by invoking the Copernican principle, which  instead serves as a cross-check of the correctness of the procedure itself. Our way of thinking is in line with the lessons from the Bianchi classification of spacetimes based on Lie groups
\cite{bianchi}. In fact, the Friedmann equation reads as
\beq
H^2= \frac{8 \pi \rho_m}{3}+\frac{\Sigma''}{a^2 \Sigma}\,,
\eeq
and indeed the only way of obtaining a homogeneous and isotropic pressure is to specify the spatial geometry as stated at the beginning of this section without any need of considering any \lq\lq horizon". 

Our procedure and result hold on any surface ${\mathcal S}$ of generic areal radius $Y$,  consistently with the Copernican principle: any spatial point shall be indistinguishable from any other by performing (thermodynamical) measurements. In contrast, the usual procedures derive the Friedmann equation on an \lq\lq horizon" and then extend it at some arbitrary location by invoking the Copernican principle.

\subsection{Static spherically symmetric black holes}
\label{sectbh}

First of all, we note that for static spherically symmetric black holes, the areal radius reduces to the radial coordinate: $Y =r$. 

As a warm-up exercise, let us investigate the simplest case of a Schwarzschild black hole. From the metric
\beq
\operatorname{d} s^2=-\left(1-\frac{2m}{r} \right)\operatorname{d} t^2+\frac{\operatorname{d} r^2}{1-\frac{2m}{r}}+r^2 \operatorname{d}\Omega^2\,,
\eeq
we compute 
\beq
\rho=\mu=\sqrt{\frac{r-2m}{2r^3}}
\eeq
and consequently obtain
\beq
M({\mathcal S})=m \qquad \Rightarrow \qquad P=-\frac{\operatorname{d} m}{4 \pi Y^2 \operatorname{d} Y}\bigg |_{S,N}=0\,.
\eeq
Let us now analyze the scenario of a generic static spherically symmetric black hole. The starting point is the metric 
\beq
\label{dist}
\operatorname{d} s^2=-f(r) \operatorname{d} t^2 +\frac{\operatorname{d} r^2}{f(r)} + r^2 \operatorname{d}\Omega^2\,.
\eeq
This ansatz is general enough for covering several black hole spacetimes, such as the Reissner-Nordstr\"om, also with and without cosmological constant, a topological defect $\epsilon_1$  \cite{topo}, and a Kiselev-like term $\epsilon_2$ \cite{kis1} 
\beq
\label{frBH}
f(r)=1+\epsilon_1-\frac{2m}{r}+\frac{Q^2}{r^2}-\frac{\Lambda}{3}r^2+\epsilon_2 r.
\eeq
Bardeen and Hayward black holes \cite{bardeen1,hayward}
\begin{eqnarray}
f(r)&=&1-\frac{2m r^2}{(r^2 +Q^2)^{3/2}}+\frac{Q^2 r^2}{(r^2 +Q^2)^2}\,, \\
f(r)&=& 1-\frac{2mr^2}{r^3+2l^2 m}\,, \qquad \Lambda=\frac{3}{l^2}\,,
\end{eqnarray}
are also accounted for by this parameterization.

By enforcing the spacetime metric (\ref{dist}) into the definition of the Einstein tensor (\ref{defG}), an explicit computation delivers
\beq
G^{r}{}_{r}=\frac{rf'(r)+f(r)-1}{r^2}\,.
\eeq

On the other hand, specifying (\ref{hawmass}) to (\ref{dist}) we obtain the Hawking mass:
\beq
\label{massbh1}
\rho=\mu=  \frac{1}{r} \sqrt{\frac{f(r)}{2}}   \qquad \Rightarrow \qquad M({\mathcal S})=\frac{[1-f(r)]r}{2} \,.
\eeq
Therefore
\begin{eqnarray}
\label{massbh2}
\frac{\operatorname{d} M({\mathcal S})}{\operatorname{d} r}=\frac{-r f'(r)+1-f(r)}{2}\,,
\end{eqnarray}
where it should be appreciated that the computation of the derivative at a generic $r$ requires information on $ M({\mathcal S})$ about that location\footnote{Computation of a derivative of a function at a certain point requires information on the function over an open interval {\it about} that point. Therefore
$\frac{\operatorname{d} M({\mathcal S})}{\operatorname{d} r_H}$ is mathematically meaningless. Should we have in mind to compute $\frac{\operatorname{d} M({\mathcal S})}{\operatorname{d} r}\Big|_{r_H}$, we should firstly compute the derivative as above and then enforce $r=r_H$ (not viceversa). }. Eventually, we arrive at
\beq
\label{pressurebh}
P =-\frac{\operatorname{d} M ({\mathcal S})}{ 4\pi r^2\, \operatorname{d}r}\bigg |_{S,N}=
\frac{G^{r}{}_{r}}{8\pi}\,.
\eeq
The following comments are now in order:
\begin{enumerate}
\item Assuming the validity  of the mixed spatial-temporal component of the Einstein equations, we have $G^{t}{}_{i} =0 \quad \Rightarrow \quad T^{t}{}_{i} =0$, and therefore the constraints of fixed entropy and number of particles are trivially satisfied across any generic surface ${\mathcal S}$ because $\delta Q=0$ from Eq.(\ref{flow}).  
\item Our result is consistent with the principle of General Covariance in General Relativity \cite[Sect.17.7]{MTW}, \cite{reality}:  the relationship between thermodynamical pressure and Einstein tensor does not depend on a specific coordinate system, which exhibits a horizon.
\item Our considered black hole spacetimes belong to the so-called Jacobson's class because they exhibit $g_{tt} \cdot g_{rr}=-1$ \cite{jacobson}. For these spacetimes $G^{r}{}_{r}=G^{t}{}_{t}$, and thus our result can be recovered from the first Tolman-Oppenheimer-Volkoff equation \cite{TOV}, {\it e.g.} 
\beq
\frac{\operatorname{d} M}{\operatorname{d} r}=4\pi r^2 \rho_m(r)=-\frac{r^2 G^{t}{}_{t}}{2}=-\frac{r^2 G^{r}{}_{r}}{2}=-4\pi r^2 P  \,.
\eeq
\end{enumerate}

\subsection{Dynamical black hole and/or inhomogeneous cosmology}
\label{sectdyn}

The Lema\^itre-Tolman-Bondi metric \cite{snyder}
\begin{eqnarray}
\label{ltb}
&& \operatorname{d} s^2=-\operatorname{d} t^2 + \frac{(Y')^2}{ 1 +2 E}\operatorname{d}r^2 +Y^2\operatorname{d} \Omega^2\,, \\
&& Y\equiv Y(t,r)\,, \qquad E=E(r)
\end{eqnarray}
admits a twofold application:
{\it (i)} For describing the expansion of an inhomogeneous spherically symmetric universe; {\it (ii)} For describing a collapse of matter leading to the formation of a black hole.
Once again, by enforcing the considered spacetime metric into the definition of Einstein tensor (\ref{defG}), we obtain
\beq
G^{r}{}_{r}=\frac{2[E-Y \ddot Y]-\dot Y^2}{Y^2}\,.
\eeq
The Hawking mass for this spacetime is:
\beq
\rho,\, \mu = \frac{\sqrt{1+2E}\mp \dot Y}{\sqrt{2} Y}      \qquad \Rightarrow \qquad M({\mathcal S})=\frac{Y}{2}\left( \dot Y^2 -2E \right) \,.
\eeq
Then, the variation of Hawking mass is given by 
\begin{eqnarray}
\frac{\operatorname{d} M({\mathcal S})}{\operatorname{d} Y}= \frac{\partial M({\mathcal S})}{\dot Y \partial t}=\frac{\dot Y^2 -2E+2 Y \ddot Y}{2 }\,,
\end{eqnarray}
and eventually we can confirm that
\beq
\label{pressurebh}
P =-\frac{\operatorname{d} M ({\mathcal S})}{ 4\pi Y^2\, \operatorname{d} Y}\bigg |_{S,N}=
\frac{G^{r}{}_{r}}{8\pi}\,.
\eeq
As for the previous cases, the constraints of fixed number of particles and entropy are trivially satisfied.

\subsection{McVittie and Einstein-Strauss spacetimes}

The McVittie and Einstein-Strauss spacetimes 
\begin{eqnarray}
\label{spacetime}
&& \operatorname{d} s^2 = - \frac{\left(1- \frac{{\mathcal M}}{2r}  \right)^2}{\left( 1+\frac{{\mathcal M}}{2r} \right)^2}   \operatorname{d} t^2 + a^2 \left( 1+ \frac{{\mathcal M}}{2r}\right)^4 ( \operatorname{d} r^2 + r^2 \operatorname{d} \theta^2 + r^2 \sin^2 \theta \operatorname{d} \phi^2)\,,\\
&& {\mathcal M}\equiv {\mathcal M}(t)\,, \qquad a\equiv a(t)
\end{eqnarray}
account for a local gravitational field embedded inside an asymptotically spatially flat homogeneous and isotropic universe. Depending on the boundary conditions, the local gravitational field can be either that of a black hole \cite{mcvittie} or that of a star \cite{strauss}. We note that here we have adopted isotropic coordinates, while we used spherical coordinates in all our previous discussions: this will allow us to show that the relationship between thermal and Einstein pressure is not a coordinate artifact. Moreover, the choice $\dot {\mathcal M}=0 $ and $a=const.$ recovers the Schwarzschild spacetime, while for ${\mathcal M}=0$ we have a spatially flat Friedmann-Lema\^itre-Robertson-Walker universe: they offer possibilities for cross-checking the results of this section.

The areal radius for such spacetimes reads as
\beq
\label{mcvittieareal}
Y = \left( 1+ \frac{{\mathcal M}}{2r}\right)^2 a r \,.
\eeq

Direct computations by inserting the considered spacetime metric into the definition of the Einstein tensor (\ref{defG}) deliver
\beq
G^{r}{}_{r}=\frac{4({\mathcal M}^2-4r^2)\ddot {\mathcal M} +8({\mathcal M} - 4r) \dot {\mathcal M}^2+4(2r + {\mathcal M})(3 {\mathcal M}-8r)H \dot {\mathcal M} - (2r + {\mathcal M})^2 (2r- {\mathcal M})(3H^2+2 \dot H) }{(2 r- {\mathcal M})^3}\,,
\eeq
and
\beq
\label{Gtr}
G^{t}{}_{r}=  \frac{8(2r +{\mathcal M})({\mathcal M} H + \dot {\mathcal M})}{({\mathcal M} -2r)^3} \,,
\eeq
where  $H\equiv H(t)=\frac{\dot a}{a}$. 

Next, we compute the Hawking mass as follows:
\begin{eqnarray}
&& \rho, \, \mu = \frac{4(2r - {\mathcal M})^2 r \pm [(2r +{\mathcal M})^4 a H +2(2r+{\mathcal M})^3 a \dot {\mathcal M}]}{\sqrt{2}(2 r+ {\mathcal M})^3(2r-{\mathcal M} )a }  \qquad \Rightarrow \qquad \\
&& M({\mathcal S})=\frac{ [(2r + {\mathcal M})^4 \,\dot Y^2+8(2r - {\mathcal M})^2 r {\mathcal M}]Y}{2[(2r - {\mathcal M}) (2r + {\mathcal M})]^2}    \,,
\end{eqnarray}
where in the second step we have used 
\begin{eqnarray}
a =\frac{4r Y}{\left(2r+{\mathcal M} \right)^2 }\,, \qquad {\rm and} \qquad 
\dot {\mathcal M} = \frac{(\dot Y-H Y)\left(2r +{\mathcal M} \right)}{2 Y}\,.
\end{eqnarray}
We note that ${\mathcal M}$ is attributed to the mass of the central astrophysical object, while $M({\mathcal S})$ is the total mass of the entire spacetime.  Then,  we have\footnote{In the Schwarzschild and Friedmann-Lema\^itre-Robertson-Walker limits, the following result is consistent with the discussions in the previous sections. }: 
\begin{eqnarray}
\label{mcvittievar}
-\frac{\partial M({\mathcal S}) }{4\pi Y^2 \dot Y \partial t}=\frac{G^{r}{}_{r}}{8 \pi}-\frac{16[H {\mathcal M}+\dot {\mathcal M}]r^3}{\pi a^2[2 \dot {\mathcal M} +(2r +{\mathcal M})H](2r +{\mathcal M})^5}\,.
\end{eqnarray}

In the right-hand side, the first term is the Einstein pressure.  The second term relates to Wald’s matter-energy flow $\delta Q$ (\ref{flow}) of the Bondi-like mass loss(gain). It vanishes in the case of ${\mathcal M}a$ being a constant in time \footnote{For 
${\mathcal M} \cdot a={\mathcal M}_0 \cdot a_0=const.$, the time evolution of the black hole mass follows from a purely gravitational redshift effect without any net accretion/evaporation of matter-energy.  In this case, the mass variation $\delta {\mathcal M}$ is completely compensated by the scale factor variation $\delta a$ in time. Moreover, the areal radius 
(\ref{mcvittieareal}) becomes a function solely of the comoving coordinate $\chi=a \cdot r$:
\beq
Y = \left( 1+ \frac{{const.}}{2\chi}\right)^2 \chi \,.
\eeq
Therefore, the evolution of the system is such that the proper separation between neighboring shells scales uniformly: according to a statistical mechanics interpretation, there is no entropy increase because there is no creation of \lq\lq disorder". }, namely, $H {\mathcal M}+\dot {\mathcal M}=0$ and $G^{t}{}_{r}=0$ from (\ref{Gtr}). Therefore, by enforcing our assessment of (\ref{flow}) via (\ref{Gtr}), we explicitly confirm that Einstein pressure $\frac{G^{r}{}_{r}}{8 \pi}$ and thermal pressure $P$ (\ref{thermorel}) match, and that a Bondi-like mass loss(gain) is not the unique possibility of contributing to a varying Hawking mass of the spacetime. The Hawking mass variation can also be generated by the work of the Einstein pressure acting on the surface element $\d\Sigma^i$.
In general, the variation of Hawking's mass delivers few different terms \cite[Eq.(5)]{mars}. In analogy, the variation of internal energy of a thermodynamic system is achieved by a combination of different quantities, which may or may not contribute to a change in the entropy. The evolution of the McVittie (or Einstein-Strauss) spacetime may not occur at fixed entropy\footnote{This is in contrast with the cases of the spacetimes discussed in the previous subsections, whose evolutions are instead adiabatic.}: what our computation has shown is that the thermal pressure relates to the change of Hawking mass occurring at fixed entropy and number of particles. The variation of the Hawking mass of the McVittie (or Einstein-Strauss) spacetime is, in general,   accompanied by a flow of matter-energy $\delta Q$. Finally, it is worthwhile to remark that we could compute the Bondi-like flux of matter-energy $\propto (H{\mathcal M}+\dot {\mathcal M} )$ without the need of assuming asymptotic spatial flatness.

\section{Discussion}
\label{ss4}

In this paper, we have shown that the mixed-rank $rr$ component of the Einstein tensor, whose value divided by $8\pi$ we dubbed ``Einstein pressure", matches the pressure entering the first law of thermodynamics in which we have identified the internal energy with Hawking mass. Our  studies conclude that the notion of \lq\lq horizon" shall not play any role,   satisfying the principle of general covariance. In the specific context of homogeneous and isotropic cosmology,  our procedure and results comply with the Copernican principle.  Thus, the pressure we have computed shall not be interpreted as required for supporting an \lq\lq horizon membrane".  Our procedure does not require the existence of any Killing Vector Field either, because it holds for both static and non-static spacetimes.  Our claims are supported by explicit computations for several spacetimes of interest in the context of general relativity.

In fact, without any energy conditions, we have derived the geometrical Ricci tensor component on the left-hand side of the Einstein field equation. We have provided its thermodynamical interpretation as the variation of Hawking's mass. We have achieved this by identifying the inverse mean flow parameter $\lambda$ in \cite[Eq.(5)]{mars} with the areal radius, which tracks the deformation of the 2-surface ${\mathcal S}$ \footnote{The areal radius of the 2-surface ${\mathcal S}$ is a function of either the radial and/or the time coordinate depending on the symmetries of the spacetime.}. Therefore, our result shows that it is consistent to insert a quantity with a thermodynamic interpretation in the right-hand side of the Einstein field equation, which actually plays the analogous role of the Equation of State in thermodynamics. Thus far, this has been an {\it ad hoc} assumption \cite{bonazzola}. 

Let us comment our findings in the different contexts of {\it (i)} a spatially flat homogeneous and isotropic universe and of {\it (ii)} static spherically symmetric black holes. Within {\it (i)}, the required positivity of the Hawking mass (\ref{hawfrw}), as for being adopted as a thermodynamical internal energy, does not cast any restriction on the Hubble function whose time derivative in an accelerated expanding universe can yield a negative pressure (\ref{ident}). In thermodynamics, such a system would be out-of-equilibrium, as discussed in \cite[P.44]{landau};  we like to point out that the negative pressure (\ref{ident}) is consistent with  the one from a cosmological constant in the right hand side of the Einstein equations.   Therefore future studies in the present theoretical framework are required to understand what thermodynamic temperature and state of the universe are and how its Equation of State relates to the Einstein equation.  Within {\it (ii)}, despite the possible divergence of the Hawking mass (\ref{massbh1}),  for non-asymptotically flat spacetimes corresponding to an open thermodynamical system without boundaries,  the pressure can still remain finite because it is a \lq\lq density" quantity (force per area),   while the internal energy constitutes a cumulative property in which the pressure is summed over an infinite volume. The Reissner-Nordstr\"om-(A)dS  black hole characterized by Eq.(\ref{frBH}) with $\epsilon_1=\epsilon_2=0$ exhibits a divergent Hawking mass  but a finite pressure,
\beq
M({\mathcal S})= \frac{6mr -3Q^2 +\Lambda r^4}{6r} \,, \qquad P=\frac{1}{8\pi}\left(\frac{Q^2}{r^4} +\Lambda\right)\,,
\eeq
in the limit $r \to \infty$.

In this paper, we have not introduced any specific notion of entropy, because our attention is restricted to the computation of pressure, which is the conjugate variable of volume. On the other hand, we have related the Clausius law for the flux of energy to the mixed-rank spatial-temporal component of the Einstein field equations. In the spirit of the procedure proposed here, we will present,   in a separate article \cite{zenodo}, a similar computation for temperature, which is the conjugate variable of entropy.  In the development of our off-horizon thermodynamical framework, we foresee that the Bekenstein bound  for entropy  $S \leq 2\pi YU $ can constitute a valid starting point because it does not need any notion of \lq\lq horizon" \cite{bek2}. The development of a complete thermodynamical paradigm, including temperature and chemical potential, will allow us to sharpen the interpretation of the latter addendum in (\ref{mcvittievar}) as either a variation of entropy or of particle number. For now, we note that the Hawking mass of a system can vary not only due to  Bondi-like loss(gain) effects, because the Einstein pressure also contributes to its variation. Astrophysical implications for the amount of emitted energy in the form of gravitational and electromagnetic waves shall be analyzed in future projects.

\section*{Acknowledgments}
DG is a member of the GNFM working group of the Italian INDAM.

\section*{Data and code availability statement}
This is a purely theoretical work with no new data, and not involving any simulation either.


\begin{thebibliography}{99}


\bibitem{bek1}
James  M. Bardeen, Brandon  Carter,  Stephen W. Hawking ,  ``The four laws of black hole mechanics",
{\hypersetup{urlcolor=vividviolet}\href{https://link.springer.com/article/10.1007/BF01645742}{ Comm. Math. Phys.  \textbf{31} (1973)  161}}.



\bibitem{hawt}
Stephen  W. Hawking,  ``Black holes and thermodynamics",
{\hypersetup{urlcolor=vividviolet}\href{https://journals.aps.org/prd/abstract/10.1103/PhysRevD.13.191}{  Phys. Rev. D  \textbf{13} (1976)  191}}.

\bibitem{information}
Jacob D. Bekenstein,  ``Black holes and entropy",
{\hypersetup{urlcolor=vividviolet}\href{https://journals.aps.org/prd/abstract/10.1103/PhysRevD.7.2333}{ Phys. Rev. D  \textbf{7} (1973)  2333}}.

 \bibitem{ruffini}
Demetrios Christodoulou,   ``Reversible and Irreversible Transformations in Black-Hole Physics",
 {\hypersetup{urlcolor=vividviolet}\href{https://journals.aps.org/prl/abstract/10.1103/PhysRevLett.25.1596}{Phys. Rev. Lett.   \textbf{25}  (1970)  1596}};
Demetrios Christodoulou,  Remo Ruffini,   ``Reversible Transformations of a Charged Black Hole",
 {\hypersetup{urlcolor=vividviolet}\href{https://journals.aps.org/prd/abstract/10.1103/PhysRevD.4.3552}{Phys. Rev. D   \textbf{4}  (1971)  3552}}.
 


\bibitem{gregorisong}
Daniele Gregoris, Yen Chin Ong,   ``Understanding Gravitational Entropy of Black Holes: A New Proposal via Curvature Invariants",
{\hypersetup{urlcolor=vividviolet}\href{https://journals.aps.org/prd/abstract/10.1103/PhysRevD.105.104017}{Phys. Rev. D   \textbf{105}  (2022)  104017}}, \href{https://arxiv.org/abs/2109.11968}{[arXiv:gr-qc/2109.11968]}.


\bibitem{waldqft}
Robert Wald,  {\it Quantum Field Theory in Curved Spacetime and Black Hole Thermodynamics},   (The University of Chicago Press, Chicago and London, 1994).


\bibitem{prlj}
Ted Jacobson,   ``Thermodynamics of Spacetime: The Einstein Equation of 
State",
{\hypersetup{urlcolor=vividviolet}\href{https://journals.aps.org/prl/abstract/10.1103/PhysRevLett.75.1260}{Phys. Rev. Lett.   \textbf{75}  (1995)  1260}}, \href{https://arxiv.org/abs/gr-qc/9504004}{[arXiv:gr-qc/9504004]};
Christopher Eling, Raf Guedens, Ted Jacobson,   ``Non-equilibrium thermodynamics of spacetime",
{\hypersetup{urlcolor=vividviolet}\href{https://journals.aps.org/prl/abstract/10.1103/PhysRevLett.96.121301}{Phys. Rev. Lett.   \textbf{96}  (2006)  121301}}, \href{https://arxiv.org/abs/gr-qc/0602001}{[arXiv:gr-qc/0602001]};
Ted Jacobson,   ``Entanglement Equilibrium and the Einstein Equation",
{\hypersetup{urlcolor=vividviolet}\href{https://journals.aps.org/prl/abstract/10.1103/PhysRevLett.116.201101}{Phys. Rev. Lett.   \textbf{116}  (2016)  201101}}, \href{https://arxiv.org/abs/1505.04753}{[arXiv:gr-qc/1505.04753]}.

\bibitem{grossmann}
Albert Einstein, Marcel Grossmann,   ``Entwurf einer verallgemeinerten Relativit\"atstheorie",
{\hypersetup{urlcolor=vividviolet}\href{https://link.springer.com/article/10.1007/BF01999515}{ Monatshefte f\"ur Mathematik und Physik   \textbf{26}  (1915)  A38}}. 



\bibitem{MTW}
Charles W. Misner, Kip S. Thorne, John Archibald Wheeler, {\it Gravitation}, (Freeman, San Francisco, 1970).

\bibitem{reality}
Roger Penrose, {\it The Road to Reality -- A Complete Guide to the Laws
of the Universe}, (Jonathan Cape, 2004).


\bibitem{drake}
Stillman Drake,  {\it Galileo Galilei: Dialogue Concerning the Two Chief World
Systems-Ptolemaic and Copernican}, (University of California, Berkeley, 1953).


\bibitem{holo1}
Gerard 't Hooft,  ``Dimensional Reduction in Quantum Gravity",  Conf. Proc. C 930308 (1993) 284,
 \href{https://arxiv.org/abs/gr-qc/9310026}{[arXiv:gr-qc/9310026]}.




\bibitem{haw1968}
Stephen  W. Hawking,  ``Gravitational Radiation in an Expanding Universe",
{\hypersetup{urlcolor=vividviolet}\href{https://aip.scitation.org/doi/abs/10.1063/1.1664615?journalCode=jmp}{ Jour. Math. Phys.  \textbf{9} (1968)  598}}.

\bibitem{landau}
L. D. Landau, E. M. Lifshitz,  {\it Statistical Physics},  (Butterworth-Heinemann, 1980).

\bibitem{zenodo}
Daniele Gregoris, She-Sheng Xue,   ``On thermodynamic systems of quasi-local Hawking mass and Willmore energy",
 \href{https://zenodo.org/records/25326732}{[zenodo/25326732]};

\bibitem{ref2}
Abhay Ashtekar,  Badri Krishnan,  ``Isolated and Dynamical Horizons and Their Applications", 
{\hypersetup{urlcolor=vividviolet}\href{https://link.springer.com/article/10.12942\%2Flrr-2004-10}{Living Rev. Rel.  \textbf{7} (2004) 10}}, \href{https://arxiv.org/abs/gr-qc/0407042}{[arXiv:gr-qc/0407042]}.

\bibitem{bondi}
Hermann Bondi, M. G. Julian Van der Burg, A. W. Kenneth Metzner,  ``Gravitational waves in general relativity, VII. Waves from axi-symmetric isolated system",
{\hypersetup{urlcolor=vividviolet}\href{https://royalsocietypublishing.org/rspa/article-abstract/269/1336/21/11286/Gravitational-waves-in-general-relativity-VII?redirectedFrom=fulltext}{ Proc. A  \textbf{269} (1962)  1336}}.

\bibitem{vanelst}
George F. R. Ellis, Henk van Elst,   ``Cosmological models (Carg\'ese lectures 1998)",
{\hypersetup{urlcolor=vividviolet}\href{https://link.springer.com/chapter/10.1007/978-94-011-4455-1_1}{NATO Adv. Study Inst. Ser. C. Math. Phys. Sci. \textbf{541} (1999) 1}}, \href{https://arxiv.org/abs/gr-qc/9812046}{[arXiv:gr-qc/9812046]}.

\bibitem{exact}
Hans Stephani, Dietrich Kramer, Malcolm MacCallum, Cornelius Hoenselaers, and Eduard Herlt,  {\it Exact Solutions of
Einstein's Field Equations}  (Cambridge University Press, Cambridge, England, 2002).

\bibitem{wald}
Robert M. Wald,  {\it General Relativity},  (The University of Chicago Press, Chicago and London, 1984).

\bibitem{pad1}
Thanu  Padmanabhan,   ``Classical and Quantum Thermodynamics of horizons in spherically symmetric spacetimes",
{\hypersetup{urlcolor=vividviolet}\href{https://iopscience.iop.org/article/10.1088/0264-9381/19/21/306}{Class. Quantum  Grav.   \textbf{19}  (2002)  5387}}, \href{https://arxiv.org/abs/gr-qc/0204019}{[arXiv:gr-qc/0204019]}.



\bibitem{NPC}
Ezra Newman, Roger Penrose, ``An Approach to Gravitational Radiation by a
Method of Spin Coefficients", {\hypersetup{urlcolor=vividviolet}\href{https://aip.scitation.org/doi/10.1063/1.1724257}{Jour. Math. Phys. \textbf{3}  (1962)   566}}.  


\bibitem{memory}
Demetrios Christodoulou,  ``Nonlinear Nature of Gravitation and Gravitational-Wave Experiments", 
{\hypersetup{urlcolor=vividviolet}\href{https://journals.aps.org/prl/abstract/10.1103/PhysRevLett.67.1486}{Phys. Rev. Lett.  \textbf{67} (1991) 1486}}.


\bibitem{hawkingpositive}
Gary W. Gibbons, Stephen W. Hawking, Gary T. Horowitz, Malcolm J. Perry,  ``Positive Mass Theorems for Black Holes",
{\hypersetup{urlcolor=vividviolet}\href{https://link.springer.com/article/10.1007/BF01213209}{Comm. Math. Phys.  \textbf{88} (1983)  295}}. 




\bibitem{bianchi}
Luigi Bianchi,  ``Sugli spazii a tre dimensioni che ammettono un gruppo continuo di movimenti", {\hypersetup{urlcolor=vividviolet}\href{https://media.accademiaxl.it/memorie/S3-VXI-1898/Bianchi267-352.pdf}{Soc. Ital. Sci. Mem. di Mat.   \textbf{11}  (1898)  267}}.

\bibitem{topo}  
Manuel Barriola, Alexander Vilenkin,  ``Gravitational field of a global monopole", {\hypersetup{urlcolor=vividviolet}\href{https://journals.aps.org/prl/abstract/10.1103/PhysRevLett.63.341}{Phys. Rev. Lett.   \textbf{63} (1989)  341}}.

\bibitem{kis1}
V.V. Kiselev,  ``Quintessence and black holes",
{\hypersetup{urlcolor=vividviolet}\href{https://iopscience.iop.org/article/10.1088/0264-9381/20/6/310}{ Class. Quantum Grav.   \textbf{20} (2003)  1187}}, \href{https://arxiv.org/abs/gr-qc/0210040}{[arXiv:gr-qc/0210040]}.

\bibitem{bardeen1}
Eloy Ay\'on-Beato, Alberto Garc\'ia, ``Regular Black Hole in General Relativity Coupled to Nonlinear Electrodynamics", {\hypersetup{urlcolor=vividviolet}\href{https://journals.aps.org/prl/abstract/10.1103/PhysRevLett.80.5056}{Phys. Rev. Lett. \textbf{80}  (1998)   5056}},
\href{https://arxiv.org/abs/gr-qc/9911046}{[arXiv:gr-qc/9911046]}.  



\bibitem{hayward}
Sean A. Hayward, ``Formation and evaporation of non-singular black holes", {\hypersetup{urlcolor=vividviolet}\href{https://journals.aps.org/prl/abstract/10.1103/PhysRevLett.96.031103}{Phys. Rev. Lett. \textbf{96}  (2006)   031103}},
\href{https://arxiv.org/abs/gr-qc/0506126}{[arXiv:gr-qc/0506126]}.  






\bibitem{jacobson}
Ted Jacobson, ``When is $g_{tt} g_{rr} = -1?$'', {\hypersetup{urlcolor=vividviolet}\href{https://iopscience.iop.org/article/10.1088/0264-9381/24/22/N02}{Class. Quant. Grav. \textbf{24} (2007) 5717}}, \href{https://arxiv.org/abs/0707.3222}{[arXiv:gr-qc/0707.3222]}.


\bibitem{TOV}
Richard C. Tolman,   ``Static Solutions of Einstein's Field Equations for Spheres of Fluid'', {\hypersetup{urlcolor=vividviolet}\href{https://journals.aps.org/pr/abstract/10.1103/PhysRev.55.364}{ Phys. Rev.  \textbf{55} (1939)  364}}; Julius Robert Oppenheimer,  George  M. Volkoff, ``On Massive Neutron Cores",
{\hypersetup{urlcolor=vividviolet}\href{https://journals.aps.org/pr/abstract/10.1103/PhysRev.55.374}{Phys. Rev.   \textbf{55} (1939)  374}}.


\bibitem{snyder}
Julius Robert Oppenheimer,  Hartland  Snyder,  ``On Continued Gravitational Contraction",
{\hypersetup{urlcolor=vividviolet}\href{https://journals.aps.org/pr/abstract/10.1103/PhysRev.56.455}{  Phys. Rev.  \textbf{56} (1939)  455}};   Abb\'e Georges Lema\^itre, ``The expanding universe",
{\hypersetup{urlcolor=vividviolet}\href{https://link.springer.com/article/10.1023/A:1018855621348}{ Annales Soc. Sci. Bruxelles A  \textbf{53} (1933)  51}};   Richard Tolman ``Effect of Inhomogeneity on Cosmological Models",
{\hypersetup{urlcolor=vividviolet}\href{https://www.jstor.org/stable/86706}{  Proc. Nat. Acad. Sci.  \textbf{20} (1934)  169}};  Hermann Bondi, ``Spherically symmetrical models in general relativity", 
{\hypersetup{urlcolor=vividviolet}\href{https://academic.oup.com/mnras/article/107/5-6/410/2601230}{  Mon. Not. Roy. Astron.  Soc.   \textbf{107} (1947)  410}}.

\bibitem{mcvittie}
George Cunliffe McVittie, ``The Mass-Particle in an Expanding Universe",
{\hypersetup{urlcolor=vividviolet}\href{https://academic.oup.com/mnras/article/93/5/325/951988}{Mon. Not. Roy. Astro. Soc.  \textbf{93} (1933)  325}}.

\bibitem{strauss}
Albert Einstein, Ernst G. Straus, ``The Influence of the Expansion of Space on the Gravitation Fields Surrounding the Individual Stars'',
{\hypersetup{urlcolor=vividviolet}\href{https://journals.aps.org/rmp/abstract/10.1103/RevModPhys.17.120}{Rev. Mod. Phys.  \textbf{17} (1945)  120}};
Albert Einstein, Ernst G. Straus, ``Corrections and Additional Remarks to our Paper: The Influence of the Expansion of Space on the Gravitation Fields Surrounding the Individual Stars'',
{\hypersetup{urlcolor=vividviolet}\href{https://journals.aps.org/rmp/abstract/10.1103/RevModPhys.18.148}{Rev. Mod. Phys.  \textbf{18} (1946)  148}}.

\bibitem{mars}
Hubert Bray, Sean Hayward, Marc Mars, Walter Simon,  ``Generalized inverse mean curvature flows in spacetime",
{\hypersetup{urlcolor=vividviolet}\href{https://link.springer.com/article/10.1007/s00220-007-0203-9}{Comm. Math. Phys.  \textbf{272} (2007)  119}}, \href{https://arxiv.org/abs/gr-qc/0603014}{[arXiv:gr-qc/0603014]}.	


\bibitem{bonazzola}
Remo Ruffini, Silvano Bonazzola,   ``Systems of self-gravitating particles in general relativity and the concept of an equation of state",
{\hypersetup{urlcolor=vividviolet}\href{https://journals.aps.org/pr/abstract/10.1103/PhysRev.187.1767}{ Phys. Rev.    \textbf{187}  (1969)  1767}}.



\bibitem{bek2}
Jacob D. Bekenstein,   ``Universal upper bound on the entropy-to-energy ratio for bounded systems",
{\hypersetup{urlcolor=vividviolet}\href{https://journals.aps.org/prd/abstract/10.1103/PhysRevD.23.287}{ Phys. Rev. D   \textbf{23}  (1981)  287}}.





 
\end{thebibliography}
\end{document}